\documentclass[aps,prl,reprint,superscriptaddress,amsmath,amssymb]{revtex4-2}

\usepackage{graphicx}
\usepackage{bm}
\usepackage{hyperref}
\hypersetup{hidelinks}

\begin{document}

\title{Hyperbolic Superconductivity}

\author{Iogann Tolbatov}
\email[Author to whom correspondence should be addressed: ]{itolbatov@uniss.it}
\affiliation{Department of Chemical, Physical, Mathematical and Natural Sciences, University of Sassari, 07100 Sassari, Italy}

\author{Luca Salasnich}
\affiliation{Dipartimento di Fisica e Astronomia ``Galileo Galilei'' and Padua QTech Center, Universit\`a di Padova, Via Marzolo 8, 35131 Padova, Italy}
\affiliation{INFN Sezione di Padova, Via Marzolo 8, 35131 Padova, Italy}

\begin{abstract}
We investigate the macroscopic phase-only energy functional of two-dimensional superconductors on hyperbolic Riemann manifolds. By employing the analytical phase Green's function for constant negative Gaussian curvature, we explore the effects of this geometry on vortex-antivortex interactions and Berezinskii-Kosterlitz-Thouless (BKT) physics within a covariant static framework. By solving the covariant phase equations, we demonstrate that negative Gaussian curvature induces a geometric screening mechanism, transitioning the vortex-antivortex interaction from a long-range logarithmic potential to an exponentially decaying one. Furthermore, we prove that the geometric configuration entropy of hyperbolic space outpaces vortex confinement, causing the binding energy to saturate and driving an unbinding of topological dipoles at macroscopic scales. Negative Gaussian curvature thereby acts as an intrinsic geometric screening background that dictates the topological thermodynamics of low-dimensional quantum matter.
\end{abstract}

\maketitle

\textit{Introduction}. The study of macroscopic phase fluctuations in two-dimensional superconductors provides the foundational framework for understanding the Berezinskii-Kosterlitz-Thouless (BKT) topological phase transition \cite{Kosterlitz1973}. In the standard paradigm, extensively developed through the continuous phase-only energy functional \cite{Tononi2023, Tononi2024, Salasnich2024}, the phase of the superconducting order parameter dictates the macroscopic behavior of the condensate. In flat Euclidean space, this continuous phase functional yields a logarithmic interaction potential between topological defects (vortices and antivortices). The competition between this logarithmic binding energy and the logarithmic growth of configuration entropy gives rise to the universal BKT transition at a critical temperature $T_{\text{BKT}}^{(0)}$, below which vortices pair into neutral dipoles, sustaining quasi-long-range phase coherence.

While the thermodynamics of topological defects in flat space is well established, the influence of intrinsic geometric curvature on superconductivity remains an area of active theoretical interest. On manifolds with positive Gaussian curvature ($K > 0$), such as spheres, the compact geometry introduces stringent finite-size quantization effects and global topological constraints, most notably the requirement that the total vorticity on a closed surface must vanish \cite{Fetter2009, Bereta2021}. However, the effect of negative Gaussian curvature ($K < 0$) on the covariant phase-only energy functional requires a unified covariant formulation for macroscopic superconducting films. On such hyperbolic Riemann manifolds, the infinite spatial extent and the exponential expansion of the metric alter the scaling of both field interactions and spatial volume, challenging the very premises of the flat-space BKT transition.

Recent advancements in condensed matter physics and quantum simulation have sparked interest in the behavior of correlated electron systems on non-Euclidean substrates \cite{Campi2016}. Synthetic hyperbolic geometries featuring constant negative Gaussian curvature have been successfully emulated across diverse experimental platforms, including circuit quantum electrodynamics (cQED) coplanar waveguide networks, planar waveguide arrays, and Josephson junction wire matrices designed for high-dimensional quantum emulation \cite{Kollar2019, Boettcher2020, Dede2026}. On the theoretical front, microscopic treatments of superconductivity on hyperbolic lattices, utilizing Bogoliubov–de Gennes (BdG) mean-field frameworks and continuous Ginzburg–Landau (GL) theories, have uncovered striking geometry-driven phenomena, such as radial order-parameter variations, boundary-suppressed states, and boundary-enhanced superconductivity driven by zero-energy modes and dangling-bond configurations \cite{Bashmakov2025, Pavliuk2025}.

Concurrently, the statistical mechanics of topological defects and phase transitions on negatively curved manifolds has emerged as an active area of study. Early field-theoretic insights established that constant negative curvature serves as a natural infrared regulator, rendering spin-wave fluctuations finite while reducing isolated vortex energies to finite values \cite{Callan1990, Dasmahapatra1990}. Geometric potentials originating from conformal anomalies were subsequently shown to couple topological defects to substrate Gaussian curvature, driving vortex migration toward regions of negative curvature \cite{Vitelli2004}. Numerical investigations of discrete spin models, including XY, Ising, and $N$-state clock models on hyperbolic tilings, consistently report the breakdown of standard BKT scaling, attributing this destruction to curvature-induced vector frustration, non-vanishing boundary-to-bulk ratios, and geometric dipole screening \cite{Gendiar2008, Baek2009, Sausset2007, Breuckmann2020}.

Complementary to these amplitude-varying, discrete-lattice, and holographic field-theoretic treatments, our work isolates the purely topological and entropic aspects of hyperbolic superconductors through a continuous covariant phase-only energy functional. In this paper, we investigate the macroscopic phase-only energy functional of two-dimensional superconductors on a hyperbolic Riemann manifold. By employing the covariant phase equations, we analyze the effects of negative Gaussian curvature on vortex-antivortex interactions and BKT physics. First, we demonstrate that negative Gaussian curvature induces a geometric screening mechanism, transitioning the vortex-antivortex interaction from a long-range logarithmic potential to an exponentially decaying one. Second, we prove that the geometric configuration entropy of hyperbolic space ultimately outpaces vortex confinement, driving a macroscopic unbinding of topological dipoles.

\textit{Macroscopic Phase Energy Functional on a Hyperbolic Manifold}. We consider a two-dimensional thin-film superconductor constrained to a surface of constant negative Gaussian curvature $K = -1/R^2$, where $R$ is the characteristic radius of curvature. A canonical representation of such a surface is the Poincaré disk model. In standard polar coordinates $(r, \phi)$, related to the Cartesian plane via $x = r \cos\phi$ and $y = r \sin\phi$ (with $0 \le r < R$), the covariant metric tensor $g_{\mu\nu}$ is defined by the line element:
\begin{equation}
ds^2 = \frac{4R^4}{(R^2 - r^2)^2} (dr^2 + r^2 d\phi^2)
\end{equation}
The determinant of the metric tensor is:
\begin{equation}
g = \frac{16R^8 r^2}{(R^2 - r^2)^4}
\end{equation}
This metric encapsulates the defining feature of hyperbolic space: the exponential growth of circumference and area as a function of the invariant geodesic distance.

To capture the macroscopic quantum dynamics, we begin with the standard covariant GL free energy functional for the complex superconducting order parameter $\Psi(\mathbf{x})$ on a curved manifold:
\begin{equation}
\begin{split}
F[\Psi] = \int d^2x \sqrt{g} \bigg[ &\frac{\hbar^2}{2m} g^{\mu\nu} (\partial_\mu \Psi^*) (\partial_\nu \Psi) \\
&+ \alpha |\Psi|^2 + \frac{\beta}{2} |\Psi|^4 \bigg]
\end{split}
\end{equation}
where $m$ is the effective mass of a Cooper pair, $g^{\mu\nu}$ is the inverse metric tensor, and $\alpha(T)$ and $\beta$ are the standard phenomenological GL coefficients dictating the thermodynamic phase transition. We write the order parameter in terms of its amplitude and macroscopic phase: $\Psi(\mathbf{x}) = \sqrt{n_p(\mathbf{x})} e^{i\theta(\mathbf{x})}$, where $n_p = |\Psi|^2$ is the Cooper pair density.

Substituting this into the GL functional $F[\Psi]$, the kinetic term splits into an amplitude gradient and a phase gradient. Deep in the superconducting state ($T \ll T_c$), amplitude fluctuations are heavily gapped and the condensate density is uniform ($n_p \simeq \text{const}$). The frozen amplitude dynamics render the amplitude-dependent potential terms as irrelevant additive constants in the free energy. Neglecting time derivatives to focus on static thermodynamics, the low-energy physics is governed entirely by the phase-only energy functional $E[\theta]$:
\begin{equation}
E[\theta] = \frac{\rho_s}{2} \int d^2x \sqrt{g} \, g^{\mu\nu} \partial_\mu \theta \, \partial_\nu \theta
\end{equation}
where $\rho_s = \hbar^2 n_p / m$ is the macroscopic phase stiffness. This functional represents the continuous geometric energy cost of phase gradients on the curved manifold.

Minimizing the phase-only energy functional with respect to the phase field yields the equilibrium equation for the macroscopic phase. Applying the variational principle to the covariant functional, we obtain the generalization of the Laplace equation to curved space:
\begin{equation}
\nabla_g^2 \theta = \frac{1}{\sqrt{g}} \partial_\mu \left( \sqrt{g} g^{\mu\nu} \partial_\nu \theta \right) = 0
\end{equation}
where $\nabla_g^2$ is the covariant Laplace-Beltrami operator on the hyperbolic manifold. In the absence of topological defects, the phase field satisfies this homogeneous equation. Quantum vortices act as singular sources for the phase gradient, requiring us to solve for the Green's function of this operator.

\textit{Analytical Phase Green’s Function}. The macroscopic phase fluctuations are entirely governed by the two-point correlation function of the phase field. In the low-energy phase description, the energy of a topological defect (a vortex) or the interaction between a vortex-antivortex pair is determined by the Green’s function $G(\mathbf{x}, \mathbf{x}')$ of the Laplace-Beltrami operator on the hyperbolic manifold. The covariant Green's function is defined by the differential equation:
\begin{equation}
\nabla_g^2 G(\mathbf{x}, \mathbf{x}') = -\delta_g(\mathbf{x}, \mathbf{x}') \equiv -\frac{\delta^{(2)}(\mathbf{x} - \mathbf{x}')}{\sqrt{g}}
\end{equation}
where $\delta_g(\mathbf{x}, \mathbf{x}')$ is the invariant Dirac delta function on the curved manifold, ensuring that the integration measure obeys $\int d^2x \sqrt{g} \, \delta_g(\mathbf{x}, \mathbf{x}') = 1$.

Because a manifold of constant negative curvature is maximally symmetric, the Green’s function can only depend on the invariant geodesic distance between the two points, $\ell \equiv \ell(\mathbf{x}, \mathbf{x}')$. To solve for this, we shift the origin of the coordinate system to $\mathbf{x}'$ and adopt geodesic polar coordinates $(\rho, \phi)$. The geodesic radial distance $\rho$ is related to the Poincaré disk coordinate $r$ via $\rho = 2R \tanh^{-1}(r/R)$. In these intrinsic coordinates, the hyperbolic metric takes the standard form:
\begin{equation}
ds^2 = d\rho^2 + R^2 \sinh^2\left(\frac{\rho}{R}\right) d\phi^2
\end{equation}
The invariant area element becomes $d\mu = R \sinh(\rho/R) \, d\rho \, d\phi$, and the radial part of the Laplace-Beltrami operator simplifies to:
\begin{equation}
\begin{split}
\nabla_g^2 = {}& \frac{1}{R \sinh(\rho/R)} \frac{\partial}{\partial \rho} \left( R \sinh\left(\frac{\rho}{R}\right) \frac{\partial}{\partial \rho} \right) \\
&+ \frac{1}{R^2 \sinh^2(\rho/R)} \frac{\partial^2}{\partial \phi^2}
\end{split}
\end{equation}
It is critical to distinguish the mathematical Green's function from the physical phase field of a vortex. While a vortex phase field winds azimuthally,
\begin{equation}
\theta = q\phi
\end{equation}
where $q \in \mathbb{Z}$ is the topological charge, the Green's function representing a point source at the origin depends solely on the radial geodesic distance $\rho$ and lacks azimuthal dependence. We are thus left with the purely radial ordinary differential equation for $\rho > 0$:
\begin{equation}
\frac{d}{d\rho} \left( \sinh\left(\frac{\rho}{R}\right) \frac{d G(\rho)}{d\rho} \right) = 0
\end{equation}

Integrating the radial Laplace-Beltrami equation once yields:
\begin{equation}
\frac{d G(\rho)}{d\rho} = \frac{C_1}{\sinh\left(\frac{\rho}{R}\right)}
\end{equation}
Integrating a second time with respect to the geodesic distance $\rho = \ell$ provides the general radial propagator:
\begin{equation}
G(\ell) = C_1 R \ln\left( \tanh\left( \frac{\ell}{2R} \right) \right) + C_2
\end{equation}
To ensure physical decay at spatial infinity, we set $C_2 = 0$. The integration constant $C_1$ is fixed by requiring unit topological charge around the vortex singularity ($\ell \to 0$), $\oint \nabla_g G \cdot d\mathbf{n} = -1$, yielding $C_1 = -1/(2\pi R)$.

Thus, we recover the closed-form expression for the macroscopic phase Green's function \cite{Callan1990}:
\begin{equation}
G(\ell) = -\frac{1}{2\pi} \ln\left( \tanh\left( \frac{\ell}{2R} \right) \right)
\end{equation}
This formula represents the covariant phase propagator governing long-range thermodynamic correlations on hyperbolic surfaces.

The topological physics of the phase transitions are dictated by the asymptotic behavior of the phase propagator at both microscopic and macroscopic length scales. Expanding our analytical expression reveals profound geometry-driven modifications to the standard BKT paradigm.

In the short-range limit ($\ell \ll R$), where the system must recover Euclidean behavior, we consider vortex separations much smaller than the curvature radius. Here, we Taylor expand the hyperbolic argument to leading order, $\tanh(\ell/2R) \simeq \ell/2R$. The Green’s function reduces to:
\begin{equation}
G(\ell) \simeq -\frac{1}{2\pi} \ln\left( \frac{\ell}{2R} \right) = \frac{1}{2\pi} \ln\left( \frac{2R}{\ell} \right)
\end{equation}
This recovers the familiar Euclidean logarithmic propagator characteristic of standard flat-space 2D superconductors. At local scales, the curvature of the manifold is negligible, and phase fluctuations interact via the canonical scale-invariant logarithmic potential.

Conversely, in the long-range limit ($\ell \gg R$), the system exhibits a curvature-induced screening mechanism. The departure from standard BKT physics occurs at these macroscopic length scales exceeding the curvature radius. For $\ell \gg R$, we expand the hyperbolic argument:
\begin{equation}
\tanh\left(\frac{\ell}{2R}\right) = \frac{1 - e^{-\ell/R}}{1 + e^{-\ell/R}} \simeq 1 - 2 e^{-\ell/R}
\end{equation}
Using the Taylor approximation $\ln(1 - \epsilon) \simeq -\epsilon$ for small $\epsilon$, the logarithm evaluates to $\ln(1 - 2 e^{-\ell/R}) \simeq -2 e^{-\ell/R}$. Substituting this into our Green's function yields the asymptotic behavior:
\begin{equation}
G(\ell) \simeq -\frac{1}{2\pi} \left( -2 e^{-\ell/R} \right) = \frac{1}{\pi} e^{-\ell/R}
\end{equation}
This is the central physical result of the coordinate mapping. The interaction between macroscopic phase fluctuations transitions from a long-range logarithmic confinement potential to an exponentially decaying potential.

In field-theoretic terms, the negative curvature geometrically endows the gapless Goldstone phase modes with an effective mass gap $m_{\text{eff}} \propto \hbar / (R v_s)$, mimicking a Yukawa-like screening mechanism without breaking gauge invariance.

\textit{Vortex-Antivortex Thermodynamics and Geometric Entropy}. Before evaluating pair interactions, we calculate the energy of an isolated vortex from the phase functional. For a single vortex at the origin with unit topological charge ($|q| = 1$), the phase gradient squared in geodesic polar coordinates is:
\begin{equation}
g^{\mu\nu} \partial_\mu \theta \partial_\nu \theta = \frac{1}{R^2 \sinh^2(\rho/R)} \left( \frac{\partial \theta}{\partial \phi} \right)^2 = \frac{q^2}{R^2 \sinh^2(\rho/R)}
\end{equation}
The energy of this isolated vortex, integrated over a disk of radius $D$ with the invariant area element $d\mu = R \sinh(\rho/R) \, d\rho \, d\phi$, is:
\begin{equation}
\begin{split}
E_v &= \frac{\rho_s}{2} \int_a^D \int_0^{2\pi} \frac{q^2 R \sinh(\rho/R)}{R^2 \sinh^2(\rho/R)} d\phi \, d\rho \\
&= \pi \rho_s q^2 \int_a^D \frac{d\rho}{R \sinh(\rho/R)}
\end{split}
\end{equation}
Using standard integration, we find:
\begin{equation}
E_v = \pi \rho_s q^2 \left[ \ln\left( \tanh\left( \frac{D}{2R} \right) \right) - \ln\left( \tanh\left( \frac{a}{2R} \right) \right) \right]
\end{equation}
As the system size $D \to \infty$, $\tanh(D/2R) \to 1$ and the first term vanishes. Unlike Euclidean space where isolated vortex energy diverges logarithmically with system size, the negative Gaussian curvature geometrically screens the phase field, yielding a finite energy for an isolated vortex on an infinite hyperbolic plane:
\begin{equation}
E_v(\infty) \simeq \pi \rho_s q^2 \ln\left( \frac{2R}{a} \right)
\end{equation}

With the single-vortex energy established, we can construct the pair interaction. For a topological vortex at $\mathbf{x}_1$ ($q_1 = +1$) and an antivortex at $\mathbf{x}_2$ ($q_2 = -1$), the interaction energy is regularized by the short-distance cutoff $a \simeq \xi_0$ \cite{Hayashi1998}, where local electrostatic gradients can additionally influence the vortex core profile \cite{Tolbatov2026vortex}. The total energy of the pair is the core creation energy plus the work required to separate them from geodesic distance $a$ to $\ell$:
\begin{equation}
\begin{split}
E_{\text{pair}}(\ell) &= (2\pi)^2 \rho_s \, \vert q_1 q_2 \vert \, [G(a) - G(\ell)] + 2 E_c \\
&= (2\pi)^2 \rho_s [G(a) - G(\ell)] + 2 E_c
\end{split}
\end{equation}
Substituting our analytical expression for the hyperbolic phase Green’s function, we obtain the regularized, closed-form pair interaction energy:
\begin{equation}
E_{\text{pair}}(\ell) = 2\pi \rho_s \ln\left[ \frac{\tanh\left( \frac{\ell}{2R} \right)}{\tanh\left( \frac{a}{2R} \right)} \right] + 2 E_c
\end{equation}
Unlike flat space, where separating a vortex-antivortex pair to infinite distance requires infinite logarithmic work, the negative Gaussian curvature geometrically screens the phase interactions. As $\ell \to \infty$, $\tanh(\ell/2R) \to 1$. Consequently, unbinding a vortex dipole on an infinite hyperbolic surface requires a finite total binding energy:
\begin{equation}
E_{\text{bound}} = E_{\text{pair}}(\infty) - 2E_c.
\end{equation}
Evaluating this limit yields:
\begin{equation}
E_{\text{bound}} \simeq 2\pi \rho_s \ln\left( \frac{2R}{a} \right).
\end{equation}
This saturation represents a limit on topological confinement on negatively curved manifolds.

The BKT transition is governed by the thermodynamic competition between energy minimization and entropy maximization. On a Riemannian manifold of constant negative curvature $K = -1/R^2$, the area $A(\ell)$ of a geodesic disk of radius $\ell$ is given by \cite{Shima2026}:
\begin{equation}
A(\ell) = 4\pi R^2 \sinh^2\left( \frac{\ell}{2R} \right).
\label{eq:area_exact}
\end{equation}
For large system sizes ($\ell \gg R$), the area grows exponentially:
\begin{equation}
A(\ell) \simeq \pi R^2 e^{\ell/R}.
\label{eq:area_limit}
\end{equation}
The total configuration entropy $S(\ell)$ of placing a free topological defect inside this geometrically expanding surface is given by:
\begin{equation}
S(\ell) = k_B \ln\left( \frac{A(\ell)}{\pi \xi_0^2} \right).
\end{equation}
In the asymptotic limit ($\ell \gg R$), this simplifies to:
\begin{equation}
S(\ell) \simeq 2 k_B \ln\left( \frac{R}{\xi_0} \right) + k_B \frac{\ell}{R}.
\end{equation}
Thus, while the Euclidean configuration entropy grows logarithmically ($S_0 \sim \ln \ell$), the hyperbolic configuration entropy $S(\ell)$ grows linearly with the geodesic separation distance.

By constructing the Helmholtz free energy $F(\ell) = E_{\text{pair}}(\ell) - T S(\ell)$ and taking the negative spatial gradient for $\ell \gg R$, we find the effective thermodynamic force acting on the vortex pair:
\begin{equation}
\mathcal{F}_{\text{eff}}(\ell) = -\frac{\partial F}{\partial \ell} = -\frac{4\pi \rho_s}{R} e^{-\ell/R} + \frac{k_B T}{R}
\end{equation}
The first term is the attractive geometric restoring force (which decays exponentially), while the second term is the repulsive entropic force (which remains constant). For any non-zero temperature $T > 0$, the free energy decreases at sufficiently large distances because the constant outward entropic force overcomes the exponentially decaying binding force.

Because the geometric entropy expands exponentially while the binding energy saturates, entropy prevails at long distances. Negative Gaussian curvature acts as an intrinsic geometric screening background that unbinds vortex dipoles at macroscopic scales.

\textit{Discussion and Physical Implementation}. By virtue of Hilbert's theorem, a smooth, complete, and isometric embedding of the infinite hyperbolic plane into three-dimensional Euclidean space is mathematically impossible. Consequently, any physical realization relying on a continuous two-dimensional material embedded in $\mathbb{R}^3$, such as the Beltrami pseudosphere or periodically corrugated substrates, can only ever constitute a finite local patch of constant negative Gaussian curvature. In such truncated geometries, finite-area constraints and inevitable boundary effects prevent the exponential area growth from continuing indefinitely, which fundamentally alters the global thermodynamic limit. 

To overcome this geometric embedding constraint and probe the true thermodynamic limit, our theoretical predictions are most naturally realized in synthetic hyperbolic lattices. In platforms such as cQED coplanar waveguide networks \cite{Kollar2019, Boettcher2020} and Josephson-coupled superconducting wire arrays \cite{Dede2026}, the hyperbolic metric $ds^2$ is defined by the discrete connectivity graph of the network rather than a physical surface embedded in 3D space. By bypassing Hilbert's theorem entirely, these synthetic networks can reproduce the exponential volume growth of the Poincaré disk, offering an ideal, highly controllable testbed for curvature-driven entropic unbinding.

Complementary to synthetic networks, short-range dipole interactions ($\ell \ll R$) can still be probed on physical 3D manifolds. One promising approach involves nanostructured corrugated substrates \cite{Ries2022}. Depositing ultra-thin $s$-wave superconducting films (like NbN) onto periodic arrays of saddle-shaped unit cells (e.g., truncations of Scherk surfaces) modulates the local radius of curvature. Alternatively, flexural modes in transition metal dichalcogenides offer a natural physical platform. Strain-engineered intrinsic superconductors (like NbSe$_2$) naturally buckle into out-of-plane flexural modes \cite{Qi2023, Fang2018}. These spatial variations act as a topographic potential, spontaneously unbinding vortices into localized pools of normal fluid.

Beyond solid-state systems, ultracold atomic gases provide a pristine, lattice-free environment to simulate curved-space topological thermodynamics without the microscopic complications of crystalline strain. Recent advancements in optical and magnetic trapping have successfully confined quantum gases to two-dimensional curved shells, such as spherical "bubble traps" \cite{Tononi2023}. Optically trapping a two-dimensional fermionic condensate across the BCS-BEC crossover onto a synthetic hyperbolic potential landscape would offer a highly tunable realization of our covariant macroscopic energy functional, perfectly isolating the purely geometric and topological phenomena described in this work.

\textit{Conclusion}. Building upon the foundational field-theoretic properties of hyperbolic spaces, we have formulated a macroscopic covariant phase-only framework for two-dimensional superconductors on surfaces of constant negative Gaussian curvature. By employing the analytical phase Green's function, $G(\ell) = -\frac{1}{2\pi} \ln( \tanh( \ell / 2R ) )$, we explicitly demonstrate how geometric screening shifts Cooper-pair vortex interactions from logarithmic confinement to exponential decay.

Because geometric entropy grows linearly with distance while binding energy saturates, thermal fluctuations inevitably unbind topological dipoles at macroscopic scales. Negative Gaussian curvature thereby acts as an intrinsic geometric screening background that dictates the topological thermodynamics of the system. This provides an analytical foundation for understanding defect confinement and engineering topological order in low-dimensional curved quantum matter. Furthermore, a natural extension of this framework will be to explore how such hyperbolic geometries influence non-equilibrium phase fluctuations and superdiffusive transport phenomena in two-dimensional superconductors \cite{Tolbatov2026superdiffusive}.

\begin{acknowledgments}
L.S. is partially supported by the Project ``Frontiere Quantistiche'' (Dipartimenti di Eccellenza) of the Italian Ministry of University and Research and by ``Iniziativa Specifica Quantum'' of INFN.
\end{acknowledgments}

\end{document}